\documentclass[journal]{IEEEtran}
\usepackage{amsmath,amsfonts}
\usepackage{algorithmic}
\usepackage{algorithm}
\usepackage{array}
\usepackage[caption=false,font=normalsize,labelfont=sf,textfont=sf]{subfig}
\usepackage{textcomp}
\usepackage{stfloats}
\usepackage{url}
\usepackage{verbatim}
\usepackage{graphicx}
\usepackage{cite}
\usepackage{bm}
\usepackage{multirow}
\usepackage{graphicx}
\usepackage{booktabs}
\usepackage{makecell}
\usepackage[hidelinks]{hyperref}
\usepackage{orcidlink} 

\begin{document}
\title{VOLT: A Foundation Model for Universal Time-Series Forecasting of Power Systems}

\author{Yanshuo Ge$^{\orcidlink{0009-0002-0788-0314}}$~\IEEEmembership{Student Member,~IEEE}, Yanzhen Zhou$^{\orcidlink{0000-0003-4212-8099}}$, Qinglai Guo$^{\orcidlink{0000-0003-1435-5796}}$,~\IEEEmembership{Fellow,~IEEE}

	\thanks{This work was supported by National Natural Science Foundation of China Authorized Number: U22B2097 and National Natural Science Foundation of China Authorized Number: 52321004. \textit{(Corresponding author: Qinglai Guo.)}}
	\thanks{The authors are with the State Key Laboratory of Power Systems, Department of Electrical Engineering, Tsinghua University, Beijing 100084, China (e-mail: geys21@mails.tsinghua.edu.cn; zhouyzh@126.com; guoqinglai@tsinghua.edu.cn).}

}

\maketitle

\begin{abstract}
The rapid deployment of renewable energy resources and the evolving characteristics of load demand have created increasing zero-shot and few-shot forecasting requirements in modern power systems. These scenarios are challenging for conventional end-to-end supervised models, which usually rely on sufficient task-specific historical data. To address this issue, this paper proposes VOLT, a covariate-informed foundation model for universal time-series forecasting of power systems. VOLT supports zero-shot forecasting for load, photovoltaic (PV) generation, and wind power generation with variable input/output lengths, variable numbers of covariates, and different temporal resolutions. By explicitly extracting target-relevant covariate information and incorporating it into the forecasting process, VOLT can effectively exploit future meteorological covariates while maintaining strong cross-dataset generalization capability. Extensive case studies show that VOLT outperforms existing time-series foundation models in zero-shot forecasting. Compared with the second-best foundation model, VOLT reduces the RMSE by 32.6\%, 13.4\%, and 7.53\% for load, PV generation, and wind power generation forecasting, respectively. In addition, VOLT achieves superior performance over representative end-to-end supervised models in both full-shot and few-shot settings. The proposed model also exhibits high computational efficiency, requiring fewer parameters, lower inference memory, and lower floating point operations than existing covariate-aware foundation models, enabling deployment and inference on consumer-grade GPUs.
\end{abstract}


\section{Introduction}
\IEEEPARstart{A}{ccurate} time-series forecasting is essential for secure and economic power-system operation~\cite{Xu2019TwoLevel}. With the rapid growth of renewable energy installations, a large number of newly commissioned wind farms and photovoltaic (PV) plants are being connected to power systems. For these new plants, only limited historical measurements are usually available, making it difficult to train end-to-end supervised forecasting models with satisfactory accuracy~\cite{8481551, 10679087}. Meanwhile, load profiles are also undergoing dynamic changes due to electrification, demand response, and evolving consumption behaviors~\cite{https://doi.org/10.1049/ein2.70017,10529235}. These emerging scenarios naturally lead to few-shot or zero-shot forecasting problems, where the target region or asset has insufficient historical data for reliable task-specific training. This limitation motivates a model that can transfer forecasting knowledge to a new dataset without dataset-specific retraining. Therefore, foundation models with strong transferability and zero-shot generalization capability are urgently needed for power-system time-series forecasting~\cite{https://doi.org/10.1049/ein2.12010}.

Existing power-system forecasting models are mainly developed under the supervised learning paradigm. A large body of task-specific models has achieved promising performance for individual forecasting tasks, such as load~\cite{11150523}, PV generation~\cite{11223958}, or wind power forecasting~\cite{11197298}. However, these models are usually trained and evaluated on a specific type of dataset with fixed input features, fixed forecasting horizons, and fixed temporal resolutions, which limits their applicability to heterogeneous forecasting scenarios. Recent studies have further explored unified end-to-end supervised models for multiple types of power-system time series, such as UniMATS~\cite{11202297}, PowerMamba~\cite{11314771}, and MSMVAN~\cite{10373886}. Although these models improve the adaptability across different power-system forecasting tasks, they still require dataset-specific training before deployment. When the forecasting object, input/output length, or covariate configuration changes, retraining or fine-tuning is often required. Moreover, their performance may degrade significantly when only limited training samples are available.

In recent years, time-series foundation models have emerged as an important research paradigm for addressing few-shot and zero-shot forecasting problems~\cite{woo2024unified,das2024decoder,ansari2025chronos,cohen2026time,ansari2024chronos,liu2025moirai,wuaurora}. By pre-training on large-scale and heterogeneous time-series datasets, these models can learn transferable temporal representations and general forecasting knowledge. It has been shown that joint training on heterogeneous, multi-domain time series improves transferability and forecasting performance compared with single-domain or task-specific training~\cite{gao2024units}. This property is particularly attractive for power-system forecasting, where different tasks share certain temporal and physical characteristics, such as the temporal periodicity of load and PV generation and the close dependence of wind and PV generation on meteorological covariates.

However, existing foundation-model-related studies still have limitations when applied to power-system forecasting. On the one hand, several foundation-model-like methods have recently been explored in power systems, such as PV generation forecasting~\cite{11214472,10679087} and load forecasting with limited data~\cite{11353017}. These methods, however, are mainly designed for a single data type or a specific forecasting task, and thus do not fully exploit the common characteristics shared by load, PV generation, and wind power generation. On the other hand, general-purpose time-series foundation models are not specifically designed for power-system forecasting. Many of them mainly focus on univariate forecasting or historical covariates~\cite{ansari2024chronos,liu2025moirai,wuaurora}, while power-system forecasting tasks strongly depend on future meteorological covariates. For example, PV generation is closely related to solar irradiance, wind power generation is highly affected by wind conditions, and load demand is often sensitive to temperature. 

Although several recent covariate-aware time-series foundation models, such as Moirai 1.0~\cite{woo2024unified}, TimesFM-2.5~\cite{das2024decoder}, Chronos-2~\cite{ansari2025chronos}, and Toto-2.0~\cite{cohen2026time}, have begun to consider exogenous covariates, these models are developed for general time-series forecasting and do not explicitly address the strong and task-dependent covariate--target relationships in power-system time series. Therefore, their forecasting accuracy is still limited in power-system applications where future meteorological information plays a critical role. To date, a foundation model that unifies multiple representative power-system forecasting tasks while fully exploiting future meteorological covariates remains largely unexplored.

Developing a foundation model for power-system time-series forecasting faces three challenges.
1) The model should unify heterogeneous forecasting tasks, including load, PV generation, and wind power generation, while maintaining zero-shot generalization capability across unseen datasets from different plants, regions, and power systems. 
2) The model should accommodate different input/output lengths, temporal resolutions, and meteorological covariate sets, instead of relying on a fixed input-output configuration or a fixed covariate dimension. 
3) The model should adapt to diverse and time-varying covariate--target relationships within a unified architecture. For instance, the effective wind speed aligned with a wind turbine depends on the rotational projection of the zonal and meridional wind components, and this projection may change over time with the turbine yaw direction. PV generation is approximately proportional to solar irradiance under given operating conditions, whereas electric load may be positively correlated with temperature in summer but negatively correlated in winter~\cite{11202297}.

To address these challenges, this paper proposes \textbf{VOLT}, a foundation model for uni\textbf{V}ersal time-series f\textbf{O}recasting of \textbf{L}oad and renewable energy in power sys\textbf{T}ems. The proposed model supports variable input/output lengths, variable temporal resolutions, and variable numbers of covariates, and can perform zero-shot forecasting for load, PV generation, and wind power generation. To enhance its adaptability to heterogeneous power-system time series, a mixture-of-experts (MoE) structure is introduced into the model backbone. Furthermore, a covariate mixer and a covariate decoder are designed to explicitly construct a target-relevant mixed covariate representation, which captures the covariate information most closely related to the target series. This representation is further utilized by a recurrent neural network (RNN) connector and a covariate-biased decoder to improve future target forecasting.

The main contributions of this paper are summarized as follows:
\begin{itemize}
	\item A general time-series foundation model is proposed for power-system forecasting. The model jointly supports load, PV generation, and wind power generation forecasting, and achieves strong zero-shot forecasting capability on unseen datasets.
	\item A covariate-aware forecasting architecture is developed to accommodate variable input/output lengths, temporal resolutions, and numbers of covariates, while capturing diverse and time-varying covariate--target relationships. 
	\item Extensive experiments are conducted on load, PV generation, and wind power generation datasets. The proposed model outperforms existing time-series foundation models and end-to-end supervised models in both zero-shot and fine-tuned settings, while requiring fewer parameters, lower inference memory, and lower floating point operations (FLOPs) than existing covariate-aware foundation models. This enables VOLT to run on most consumer-grade GPUs.
\end{itemize}

\section{Problem Formulation and Solution Framework}
\subsection{Problem Formulation}
Forecasting tasks in power systems can be cast as time-series forecasting problems with exogenous covariates. Let 
$\bm{X}\in \mathbb{R}^{T}$ denote the historical observations of the target variable over a look-back window of length $T$, and let $\bm{Z}\in \mathbb{R}^{(T+H)\times C}$ denote the meteorological covariates spanning both the historical and forecasting horizons, where $H$ is the prediction horizon and $C$ is the number of covariates. 
The future meteorological covariates are typically available from numerical weather prediction (NWP) products and can provide valuable exogenous information for improving forecasting accuracy. 
The objective is to learn a parameterized forecasting function 
$\mathcal{F}_{\theta}(\cdot)$ that maps the historical target series and the corresponding meteorological covariates to the future target values 
$\bm{Y}\in \mathbb{R}^{H}$. 
Accordingly, the forecasting problem can be formulated as
\begin{equation}
	\label{problem_formulation}
	\widehat{\bm{Y}} = \mathcal{F}_{\theta}(\bm{X}, \bm{Z})
\end{equation}
where $\widehat{\bm{Y}}\in \mathbb{R}^{H}$ denotes the predicted target sequence. 

\subsection{Solution Framework}
\begin{figure}[!h]
	\centering
	\includegraphics[width=3.5in]{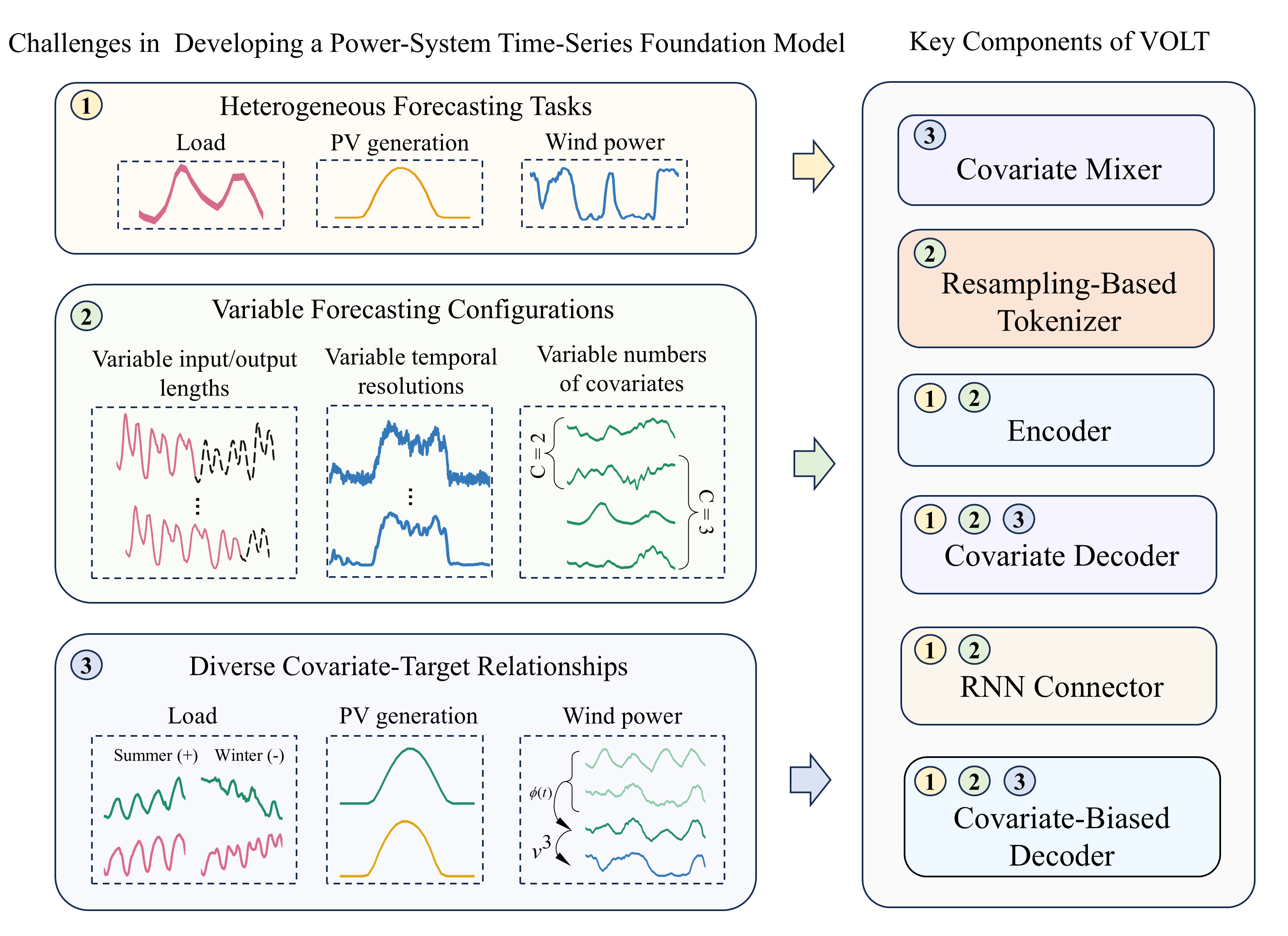}
	\caption{Design challenges and key architectural components of VOLT.}
	\label{challenges_and_components}
\end{figure}

As shown in Fig.~\ref{challenges_and_components}, to address the three challenges identified in the introduction, VOLT is designed with several key components, including the covariate mixer, resampling-based tokenizer, encoder, covariate decoder, RNN connector, and covariate-biased decoder. Each component is associated with one or more challenges in designing a power-system time-series foundation model.

To address task heterogeneity, the encoder, covariate decoder, RNN connector, and covariate-biased decoder employ MoE layers that route load, PV, and wind-generation inputs to task-dependent expert combinations within a unified architecture.  

Temporal attention in the encoder and covariate-biased decoder, together with recurrent generation in the RNN connector, accommodates variable sequence lengths and forecasting horizons. The tokenizer maps series with different sampling intervals to the pre-training resolution by downsampling or linear interpolation, whereas covariate-wise cross-attention in the covariate decoder accommodates varying covariate sets.  

The covariate mixer extracts the covariate combination most strongly linearly associated with the target within each input-output window, and the covariate decoder complements it with nonlinear representations. These representations guide the RNN connector and covariate-biased decoder to model diverse and time-varying covariate--target relationships.

\section{Method}
\begin{figure*}[!t]
	\centering
	\includegraphics[width=7in]{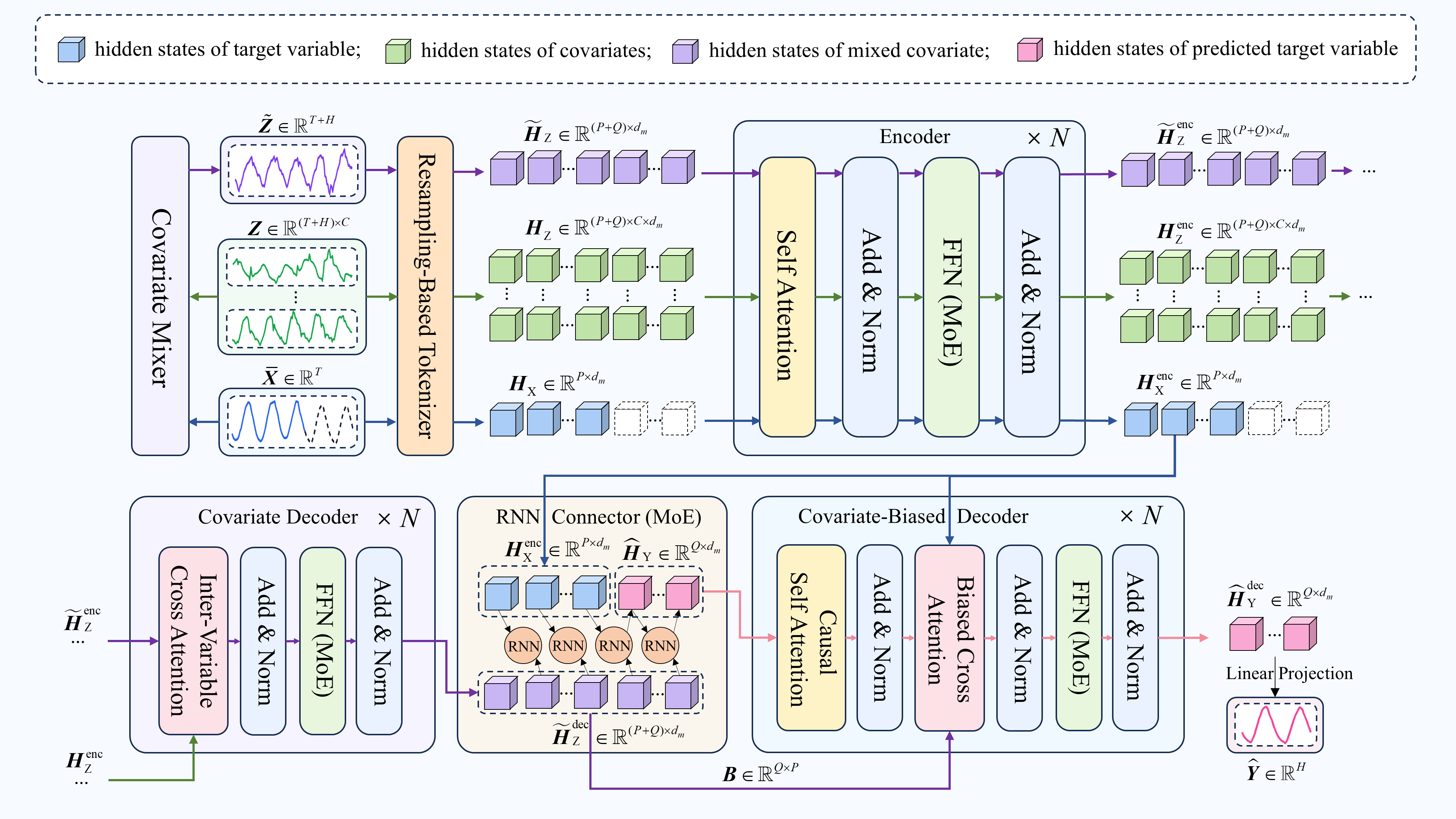}
	\caption{Overall architecture of VOLT.}
	\label{model_structure}
\end{figure*}

The overall architecture of VOLT is illustrated in Fig.~\ref{model_structure}. After normalizing the historical target series, a covariate mixer derives a target-relevant mixed covariate sequence. The target series, individual covariates, and mixed sequence are tokenized and encoded by a shared MoE encoder. A covariate decoder captures nonlinear covariate--target dependencies, after which an RNN connector generates initial future target representations that are refined by a covariate-biased decoder. A linear projection and inverse normalization then yield the forecast.

\subsection{Normalization}
To mitigate the adverse effect of non-stationarity in the target series, reversible instance normalization (RevIN) is adopted as a preprocessing operation~\cite{kim2021reversible}. RevIN normalizes each input instance using its own statistics, thereby reducing distribution shifts across temporal samples. In the proposed VOLT, RevIN is first applied to the historical target series $\bm{X}$ before it is fed into the main forecasting backbone, as formulated by
\begin{equation}
	\label{RevIN}
	\bar{\bm{X}} = \frac{\bm{X}-\mu(\bm{X})}{\sigma(\bm{X})},
\end{equation}
where $\mu(\bm{X})$ and $\sigma(\bm{X})$ denote the mean and standard deviation of $\bm{X}$, respectively.

\subsection{Covariate Mixer}

Covariate--target dependencies can vary across tasks and over time, making fixed parametric mappings inadequate. We therefore propose a sample-adaptive covariate mixer based on a time-weighted maximum correntropy criterion (MCC).

Let $\bm{Z}_{\mathrm{h}}\in\mathbb{R}^{T\times C}$ denote the historical covariates. The mixer estimates a sample-specific weight vector $\bm{W}\in\mathbb{R}^{C}$ such that the mixed covariate $\bm{Z}_{\mathrm{h}}\bm{W}$ approximates $\bar {\bm{X}}$. A basic formulation is the least-squares problem
\begin{equation}
	\bm{W}^{*}
	=
	\arg\min_{\bm{W}}
	\left\|
	\bar {\bm{X}}
	-
	\bm{Z}_{\mathrm{h}}\bm{W}
	\right\|_2^2
\end{equation}

Since conventional least squares is sensitive to abnormal samples and measurement noise, MCC is introduced to suppress large residuals. Moreover, recent observations are generally more informative for forecasting than distant ones; therefore, a temporal weight $\alpha_t = \frac{t-1}{T-1}$ is assigned to each time step. The resulting time-weighted MCC objective is formulated as
\begin{equation}
	\bm{W}^{*}
	=
	\arg\max_{\bm{W}}
	\sum_{t=1}^{T}
	\alpha_t
	\exp\left(
	-\frac{
		\left(\bar{x}_t-\bm{z}_t^{\top}\bm{W}\right)^2
	}{2\sigma^2}
	\right)
\end{equation}
where $\bar{x}_t$ denotes the normalized target value at time step $t$; 
$\bm{z}_t\in\mathbb{R}^{C}$ is the corresponding covariate vector; 
and $\sigma$ is the kernel bandwidth. The optimization problem can be efficiently solved by iteratively reweighted least squares (IRLS). After $\bm{W}^{*}$ is obtained, the covariates over both the look-back and forecasting horizons are aggregated as
\begin{equation}
	\widetilde{\bm{Z}}
	=
	\bm{Z}\bm{W}^{*}
\end{equation}
where $\bm{Z}\in\mathbb{R}^{(T+H)\times C}$ and $\widetilde{\bm{Z}}\in\mathbb{R}^{T+H}$ denote the original and mixed covariate sequences, respectively. In this way, $\widetilde{\bm{Z}}$ explicitly represents the covariate combination that is most linearly associated with the target series for the current sample.

\subsection{Resampling-Based Tokenizer}
In the resampling-based tokenizer, the normalized historical target series $\bar{\bm{X}}$, the covariates $\bm{Z}$, and the mixed covariate $\widetilde{\bm{Z}}$ are first resampled, if necessary, to a unified temporal resolution through linear interpolation or downsampling. This resampling operation ensures that the temporal information contained in each patch is represented at a consistent resolution across different input sources. After resampling, the sequences are divided into non-overlapping patches of length $L_{\rm P}$. Each patch is then mapped to a $d_{\rm m}$-dimensional token through a shared linear projection
$\mathrm{Linear}(\cdot): \mathbb{R}^{L_{\rm P}} \rightarrow \mathbb{R}^{d_{\rm m}}$, yielding the token representations $\bm{H}_{\mathrm{X}}\in \mathbb R^{P\times d_{\mathrm m}}$, $\bm{H}_{\mathrm{Z}}\in \mathbb R^{(P+Q)\times C\times d_{\mathrm m}}$, and $\widetilde{\bm{H}}_{\mathrm{Z}}\in \mathbb R^{(P+Q)\times d_{\mathrm m}}$, respectively. Since all inputs belong to the time-series modality, the same projection layer is shared across them, which promotes a unified tokenization process and improves generalization across different input sources.

\subsection{Encoder}
The encoder in VOLT adopts the standard Transformer encoder architecture, where each block comprises a temporal self-attention sublayer and a feed-forward network (FFN), together with residual connections and layer normalization. To enhance its adaptability to heterogeneous power-system time series, the FFN is further equipped with an MoE structure. Specifically, the token representations $\bm{H}_{\mathrm{X}}$, $\bm{H}_{\mathrm{Z}}$, and $\widetilde{\bm{H}}_{\mathrm{Z}}$ are independently fed into the shared encoder, producing $\bm{H}_{\mathrm{X}}^{\mathrm{enc}}\in \mathbb R^{P\times d_{\mathrm m}}$, $\bm{H}_{\mathrm{Z}}^{\mathrm{enc}}\in \mathbb R^{(P+Q)\times C\times d_{\mathrm m}}$, and $\widetilde{\bm{H}}_{\mathrm{Z}}^{\mathrm{enc}} \in \mathbb R^{(P+Q)\times d_{\mathrm m}}$, respectively. The detailed computation of each encoder block is described as follows:

Let $\bm{H}^{(0)}$ denote a generic input token sequence to the shared encoder, where $\bm{H}^{(0)}\in\{\bm{H}_{\mathrm{X}},\bm{H}_{\mathrm{Z}},\widetilde{\bm{H}}_{\mathrm{Z}}\}$. For the $n$-th encoder block, temporal self-attention is first performed along the patch dimension:
\begin{equation}
	\bm{S}^{(n)}
	=
	\mathrm{LN}
	\left(
	\bm{H}^{(n-1)}
	+
	\mathrm{MSA}
	\left(
	\bm{H}^{(n-1)}
	\right)
	\right)
\end{equation}
where $\mathrm{MSA}(\cdot)$ denotes multi-head self-attention and $\mathrm{LN}(\cdot)$ denotes layer normalization. 

The FFN sublayer is implemented by an MoE module. Given $\bm{S}^{(n)}$, the output of the MoE-FFN is defined as
\begin{equation}
	\mathrm{MoE\text{-}FFN}(\bm{S}^{(n)})
	=
	\sum_{e\in \mathcal{T}_k(\bm{S}^{(n)})}
	g_e(\bm{S}^{(n)}) \bm{f}_e(\bm{S}^{(n)})
\end{equation}
where $\mathcal{T}_k(\cdot)$ represents the top-$k$ experts that have been selected by the router; $\bm{f}_e(\cdot)$ denotes the $e$-th FFN expert; and $g_e(\cdot)$ is the corresponding routing weight. The routing weights are obtained by
\begin{equation}
	\bm{g}
	\left(
	\bm{S}^{(n)}
	\right)
	=
	\mathrm{Softmax}
	\left(
	\bm{S}^{(n)}
	\bm{W}^{\mathrm G}
	\right)
\end{equation}
where $\bm{W}^{\mathrm G}$ denotes the learnable projection matrix of the router.

Each expert is a two-layer FFN:
\begin{equation}
	\bm{f}_e(\bm{S}^{(n)})
	=
	\phi
	\left(
	\bm{S}^{(n)}
	\bm{W}_{e,1}
	+
	\bm{b}_{e,1}
	\right)
	\bm{W}_{e,2}
	+
	\bm{b}_{e,2}
\end{equation}
where $\bm{W}_{e,1}\in \mathbb{R}^{d_{\mathrm m} \times d_{\mathrm{ff}}}$ and $\bm{W}_{e,2}\in \mathbb{R}^{d_{\mathrm{ff}} \times d_{\mathrm m}}$ denote the learnable weight matrices of the $e$-th expert, with $d_{\mathrm{ff}}$ being the FFN dimension; $\bm{b}_{e,1}\in \mathbb{R}^{d_{\mathrm{ff}}}$ and $\bm{b}_{e,2} \in \mathbb{R}^{d_{\mathrm m}}$ are the corresponding bias vectors; and $\phi(\cdot)$ denotes the activation function. The output of the $n$-th encoder block is then obtained through a residual connection followed by layer normalization:
\begin{equation}
	\bm{H}^{(n)}
	=
	\mathrm{LN}
	\left(
	\bm{S}^{(n)}
	+
	\mathrm{MoE\text{-}FFN}
	\left(
	\bm{S}^{(n)}
	\right)
	\right)
\end{equation}
After stacking $N$ encoder blocks, the encoded representation is given by $\bm{H}^{(N)}$.

\subsection{Covariate Decoder}
The covariate mixer aggregates the covariate components that are most linearly associated with the target variable into the mixed covariate $\widetilde{\bm{Z}}$, which is subsequently encoded as $\widetilde{\bm{H}}_{\mathrm{Z}}^{\mathrm{enc}}$. However, covariates may also exhibit nonlinear dependencies with the target variable. For example, wind power output is approximately cubic with respect to wind speed. To capture such nonlinear covariate information, we design a covariate decoder to further extract covariate representations that are beneficial for target series forecasting.

In the covariate decoder, $\widetilde{\bm{H}}_{\mathrm{Z}}^{\mathrm{enc}}$ attends to $\bm{H}_{\mathrm{Z}}^{\mathrm{enc}}$ through inter-variable cross-attention, followed by an MoE-FFN, with residual connections and layer normalization applied to each sublayer. Unlike temporal attention in the encoder, the attention operation in the covariate decoder is performed along the variable dimension to capture interactions among covariate representations. By stacking $N$ such decoder blocks, $\widetilde{\bm{H}}_{\mathrm{Z}}^{\mathrm{enc}}$ is transformed into $\widetilde{\bm{H}}_{\mathrm{Z}}^{\mathrm{dec}} \in \mathbb{R}^{(P+Q)\times d_{\mathrm{m}}}$, which incorporates both the target-relevant linear and nonlinear inter-variable information. The detailed computation of each covariate decoder block is described as follows:

Let $\widetilde{\bm{H}}^{(0)}=\widetilde{\bm{H}}_{\mathrm{Z}}^{\mathrm{enc}}$. For the $n$-th covariate decoder block, $\widetilde{\bm{H}}^{(n-1)}$ serves as the query, while $\bm{H}_{\mathrm Z}^{\mathrm{enc}}$ serves as the key and value. The inter-variable cross-attention sublayer is formulated as

\begin{equation}
	\widetilde{\bm{S}}^{(n)}
	=
	\mathrm{LN}
	\left(
	\widetilde{\bm{H}}^{(n-1)}
	+
	\mathrm{MCA}_{\mathrm{var}}
	\left(
	\widetilde{\bm{H}}^{(n-1)}, \bm{H}_{\mathrm Z}^{\mathrm{enc}}, \bm{H}_{\mathrm Z}^{\mathrm{enc}}
	\right)
	\right)
\end{equation}
where $\mathrm{MCA}_{\mathrm{var}}(\cdot)$ denotes multi-head cross-attention along the variable dimension. Since each patch only requires attention between one mixed-covariate token and $C$ covariate tokens, the inter-variable cross-attention complexity is reduced to $\mathcal O(C)$, compared with $\mathcal O(C^2)$ for conventional inter-variable self-attention.

The cross-attended representation is then passed through an MoE-FFN with residual connection and layer normalization:
\begin{equation}
	\widetilde{\bm{H}}^{(n)}
	=
	\mathrm{LN}
	\left(
	\widetilde{\bm{S}}^{(n)}
	+
	\mathrm{MoE\text{-}FFN}
	\left(
	\widetilde{\bm{S}}^{(n)}
	\right)
	\right)
\end{equation}
where the MoE-FFN follows the same formulation as that used in the encoder. After stacking $N$ covariate decoder blocks, the final decoded covariate representation $\widetilde{\bm{H}}_{\mathrm{Z}}^{\mathrm{dec}}$ is given by $\widetilde{\bm{H}}^{(N)}$. 

\subsection{RNN Connector}

Given the encoded historical target representation \(\bm{H}_{\mathrm X}^{\mathrm{enc}}\) and decoded covariate representation \(\widetilde{\bm{H}}_{\mathrm Z}^{\mathrm{dec}}\), the RNN connector generates the initial future target representation \(\widehat{\bm{H}}_{\mathrm Y}\) using a fixed-length rolling window, as summarized in Algorithm~\ref{alg:rolling_connector}. Each input token concatenates a target token with the one-patch-ahead covariate token, thereby incorporating available future covariate information. At each step, the MoE-RNN processes the current window. Its last hidden state is projected to a future target token, which is concatenated with the next covariate token to update the window.

\begin{algorithm}[t]
	\caption{MoE-RNN Connector}
	\label{alg:rolling_connector}
	\begin{algorithmic}[1]
		\REQUIRE Historical target tokens $\bm{H}_{\mathrm X}^{\mathrm{enc}}=\{\bm{h}_{1}^{\mathrm X},\ldots,\bm{h}_{P}^{\mathrm X}\}$, decoded covariate tokens $\widetilde{\bm{H}}_{\mathrm Z}^{\mathrm{dec}}=\{\widetilde{\bm{h}}_{1}^{\mathrm Z},\ldots,\widetilde{\bm{h}}_{P+Q}^{\mathrm Z}\}$
		\ENSURE Initial future target representation $\widehat{\bm{H}}_{\mathrm Y}$
		\FOR{$p=1$ to $P$}
		\STATE $\bm{r}_{p} \leftarrow [\bm{h}_{p}^{\mathrm X};\widetilde{\bm{h}}_{p+1}^{\mathrm Z}]$
		\ENDFOR
		\STATE $\bm{R} \leftarrow [\bm{r}_{1},\ldots,\bm{r}_{P}]$
		\FOR{$q=1$ to $Q$}
		\STATE $\bm{O} \leftarrow \mathrm{Last}(\mathrm{MoE\text{-}RNN}(\bm{R}))$
		\STATE $\widehat{\bm{h}}_{P+q}^{\mathrm Y} \leftarrow \mathrm{Projection}(\bm{O})$
		\IF{$q<Q$}
		\STATE $\bm{r}_{P+q} \leftarrow [\widehat{\bm{h}}_{P+q}^{\mathrm Y};\widetilde{\bm{h}}_{P+q+1}^{\mathrm Z}]$
		\STATE $\bm{R} \leftarrow [\bm{r}_{q+1},\ldots,\bm{r}_{P+q}]$
		\ENDIF
		\ENDFOR
		\STATE $\widehat{\bm{H}}_{\mathrm Y} \leftarrow [\widehat{\bm{h}}_{P+1}^{\mathrm Y},\ldots,\widehat{\bm{h}}_{P+Q}^{\mathrm Y}]$
		\RETURN $\widehat{\bm{H}}_{\mathrm Y}$
	\end{algorithmic}
\end{algorithm}

\subsection{Covariate-Biased Decoder}
Given the initial future target representation $\widehat{\bm{H}}_{\mathrm Y}$ generated by the RNN connector, a covariate-biased decoder is introduced to further refine the target representation for final forecasting. The decoder largely follows the standard Transformer decoder architecture, while replacing the conventional cross-attention sublayer with a bias-guided cross-attention mechanism. This design is motivated by the observation that time periods with similar covariate patterns often exhibit similar target behaviors. Accordingly, the covariate-derived bias guides each decoder token to focus more on historical target tokens associated with similar covariate conditions. The detailed computation of each decoder block is described as follows:

Let $\bm{\widehat{H}}^{(0)}=\widehat{\bm{H}}_{\mathrm Y}$ denote the initial future target representation generated by the RNN connector, and divide the decoded mixed-covariate representation into historical and future parts:
$\widetilde{\bm{H}}_{\mathrm {Z,h}}^{\mathrm{dec}}\in\mathbb{R}^{P\times d_{\mathrm m}}$ and
$\widetilde{\bm{H}}_{\mathrm {Z,f}}^{\mathrm{dec}}\in\mathbb{R}^{Q\times d_{\mathrm m}}$.
A covariate-guided attention bias $\bm{B}\in\mathbb{R}^{Q\times P}$ is computed as
\begin{equation}
	\bm{B}
	=
	\widetilde{\bm{H}}_{\mathrm {Z,f}}^{\mathrm{dec}}
	\bm{W}^{\mathrm B}
	\left(
	\widetilde{\bm{H}}_{\mathrm {Z,h}}^{\mathrm{dec}}
	\right)^{\top}
\end{equation}
where $\bm{W}^{\mathrm B}\in\mathbb{R}^{d_{\mathrm m}\times d_{\mathrm m}}$ is a learnable bilinear projection matrix. The element $B_{q,p}$ measures the covariate-based relevance between the $q$-th future token and the $p$-th historical token.

For the $n$-th decoder block, causal self-attention is first applied to the future target representation:
\begin{equation}
	\widehat{\bm{S}}^{(n)}
	=
	\mathrm{LN}
	\left(
	\bm{\widehat{H}}^{(n-1)}
	+
	\mathrm{MSA}_{\mathrm{causal}}
	\left(
	\bm{\widehat{H}}^{(n-1)}
	\right)
	\right)
\end{equation}
where $\mathrm{MSA}_{\mathrm{causal}}(\cdot)$ denotes temporal multi-head self-attention with a causal mask.

Then, bias-guided cross-attention is performed by using $\widehat{\bm{S}}^{(n)}$ as the query and $\bm{H}_{\mathrm X}^{\mathrm{enc}}$ as both key and value:
\begin{equation}
	\bm{C}^{(n)}
	=
	\mathrm{LN}
	\left(
	\widehat{\bm{S}}^{(n)}
	+
	\mathrm{MCA}_{\mathrm{bias}}
	\left(
	\widehat{\bm{S}}^{(n)},\bm{H}_{\mathrm X}^{\mathrm{enc}},\bm{H}_{\mathrm X}^{\mathrm{enc}};\bm{B}
	\right)
	\right)
\end{equation}
where $\mathrm{MCA}_{\mathrm{bias}}(\cdot)$ denotes multi-head cross-attention with covariate-guided bias. Specifically, for the $r$-th attention head, the bias-guided cross-attention output is calculated as
\begin{equation}
	\bm{O}_{r}^{(n)}
	=
	\mathrm{Softmax}
	\left(
	\frac{
		\bm{Q}_{r}^{(n)}
		\left(\bm{K}_{r}\right)^{\top}
	}{\sqrt{d_k}}
	+
	\bm{B}
	\right)
	\bm{V}_{r}
\end{equation}
where
\begin{equation}
	\bm{Q}_{r}^{(n)}=\widehat{\bm{S}}^{(n)}\bm{W}_{r}^{\mathrm Q},\quad
	\bm{K}_{r}=\bm{H}_{\mathrm X}^{\mathrm{enc}}\bm{W}_{r}^{\mathrm K},\quad
	\bm{V}_{r}=\bm{H}_{\mathrm X}^{\mathrm{enc}}\bm{W}_{r}^{\mathrm V}
\end{equation}
Here, $\bm{W}_{r}^{\mathrm Q}$, $\bm{W}_{r}^{\mathrm K}$, and $\bm{W}_{r}^{\mathrm V}$ are the learnable query, key, and value projection matrices for the $r$-th attention head, respectively; $d_k$ is the dimension of each key vector; and the bias term $\bm{B}$ explicitly guides the cross-attention to focus on historical target tokens whose covariate patterns are more relevant to the future covariates.

Subsequently, the output of the decoder block is obtained through the MoE-FFN sublayer:
\begin{equation}
	\widehat{\bm{H}}^{(n)}
	=
	\mathrm{LN}
	\left(
	\bm{C}^{(n)}
	+
	\mathrm{MoE\text{-}FFN}
	\left(
	\bm{C}^{(n)}
	\right)
	\right)
\end{equation}
where the MoE-FFN follows the same formulation as that used in the encoder. After stacking $N$ decoder blocks, the refined future target representation is obtained as
$\widehat{\bm{H}}_{\mathrm {Y}}^{\mathrm{dec}}=\widehat{\bm{H}}^{(N)}\in \mathbb R^{Q\times d_\mathrm m}$. 

Finally, a linear projection maps $\widehat{\bm{H}}_{\mathrm {Y}}^{\mathrm{dec}}$ to the prediction in the normalized space, and the inverse operation of resampling and RevIN is then applied to obtain the final forecasted target series $\widehat{\bm{Y}}\in \mathbb{R}^{H}$.

\section{Case Study}
\subsection{Datasets and Training Details}
\subsubsection{Dataset for Pre-training}
To train the foundation forecasting model, we construct a large-scale power-system time-series dataset covering three representative forecasting tasks, namely load, PV generation, and wind power generation. All time series are organized into a unified CSV format at a temporal resolution of 15 minutes and normalized by their maximum values. The resulting dataset for pre-training contains 432 time-series files, comprising 153 load series, 113 PV generation series, and 166 wind power generation series, with a total of 81,597,024 time steps. The data are collected from multiple public or commonly used power-system data sources, including the U.S. Energy Information Administration (EIA) Open Data~\cite{eia_open_data}, Open Power System Data (OPSD)~\cite{wiese2019open}, GEFCom2012~\cite{hong2014gefcom2012}, GEFCom2014~\cite{hong2016gefcom2014}, the RTE API Data platform in France~\cite{rte_api_data}, Elia in Belgium~\cite{elia_open_data}, and SMARD in Germany~\cite{smard_market_data}. In addition, the dataset also includes several Chinese data-competition datasets~\cite{digital_china_2024_offshore_wind,longyuan_wind_dataset} as well as provincial and municipal datasets. These heterogeneous data sources provide diverse temporal patterns and geographical conditions, which are beneficial for learning transferable forecasting representations.

\subsubsection{Dataset for Evaluation}
\label{subsubsec:test_dataset}

As summarized in Table~\ref{tab:zeroshot_dataset}, an independent evaluation dataset comprising 15 CSV files from EIA and OPSD is constructed. To prevent data leakage, these files and data from the same or geographically overlapping regions are excluded from pre-training. The dataset spans load, PV generation, and wind power generation across the United States and Europe, providing a cross-region, cross-climate, and cross-system benchmark under unseen conditions.

\begin{table}[t]
	\centering
	\caption{Summary of the Evaluation Dataset by Data Type and Geographical Coverage.}
	\label{tab:zeroshot_dataset}
	\renewcommand{\arraystretch}{1.2}
	\begin{tabular}{ccc}
		\toprule[1.2pt]
		Data Type & Source & Geographical Coverage \\
		\midrule
		Load 
		& EIA 
		& \makecell[l]{
			EPE: southwestern U.S.\\[2pt]
			FLA: southeastern U.S.\\[2pt]
			MISO: central U.S.\\[2pt]
			NYIS: northeastern U.S.\\[2pt]
			TPWR: northwestern U.S.
			} \\
		\midrule
		PV 
		& OPSD 
		& \makecell[l]{
			DK: northern Europe\\[2pt]
			GB: northwestern Europe\\[2pt]
			IT: southern Europe\\[2pt]
			PT: southwestern Europe\\[2pt]
			RO: southeastern Europe\\[2pt]
			} \\
		\midrule
		Wind 
		& EIA 
		& \makecell[l]{
			BPAT: northwestern U.S.\\[2pt]
			ERCO: south-central U.S.\\[2pt]
			MISO: central U.S.\\[2pt]
			PACW: western U.S.\\[2pt]
			PJM: eastern U.S.
			} \\
		\bottomrule[1.2pt]
	\end{tabular}
\end{table}

\subsubsection{Training Details}
\label{training_details}
The proposed model is pre-trained on the constructed dataset for pre-training using a look-back window of $T=864$ time steps and a forecasting horizon of $H=96$ time steps, corresponding to 9 days of historical observations and one-day-ahead forecasts at a 15-min resolution. The model is optimized using AdamW with an initial learning rate of $6\times10^{-5}$ and trained for 10 epochs. The training process is conducted on an NVIDIA A100 GPU with a batch size of 2048. The main model hyperparameters are summarized in Table~\ref{tab:training_config}.

\begin{table}[t]
	\centering
	\caption{Main Hyperparameters of VOLT.}
	\label{tab:training_config}
	\renewcommand{\arraystretch}{1.15}
	\begin{tabular}{ccc}
		\toprule[1.2pt]
		Hyperparameter & Symbol & Setting \\
		\midrule
		Patch length & $L_{\rm P}$ & 32 \\
		Model dimension & $d_{\rm m}$ & 256 \\
		FFN hidden dimension & $d_{\rm ff}$ & 1024 \\
		Number of layers & $N$ & 3 \\
		Number of MoE experts & $E$ & 12 \\
		Number of selected experts & $|\mathcal{T}_k|$ & 2 \\
		\bottomrule[1.2pt]
	\end{tabular}
\end{table}

\subsection{Zero-shot Tests with Foundation Models}
\label{zero-shot_tests_with_foundation_models}
Zero-shot forecasting experiments are conducted on the aforementioned dataset for evaluation to compare the proposed model with existing time-series foundation models, including TimesFM-2.5~\cite{das2024decoder}, Moirai 1.0~\cite{woo2024unified}, Chronos-1~\cite{ansari2024chronos}, Moirai 2.0~\cite{liu2025moirai}, Chronos-2~\cite{ansari2025chronos}, Toto-2.0~\cite{cohen2026time}, and Aurora~\cite{wuaurora}. For each foundation model, the largest publicly available checkpoint on Hugging Face is used. Among the evaluated models, VOLT, Toto-2.0, Chronos-2, Moirai 1.0, and TimesFM-2.5 support the incorporation of future meteorological covariates for forecasting. In contrast, Aurora, Moirai 2.0, and Chronos-1 are used as univariate time-series foundation models and thus cannot exploit future meteorological covariates as auxiliary inputs.

\subsubsection{Main Results}
The forecasting performance is assessed using the mean absolute error (MAE), root mean square error (RMSE), and coefficient of determination ($R^2$). The results are summarized in Table~\ref{tab:model_performance_foundation}.

The zero-shot forecasting results show that the proposed model achieves the best performance on the load, PV, and wind datasets. Compared with Chronos-2, which provides the second-best overall performance, the proposed model reduces the RMSE by 32.6\%, 13.4\%, and 7.53\% for load, PV, and wind forecasting, respectively. These results demonstrate the superior forecasting capability of the proposed model for power-system time-series forecasting compared with existing general-purpose time-series foundation models. In addition, models that incorporate future meteorological covariates generally outperform univariate foundation models that do not use such information, confirming the importance of future meteorological covariates in power-system forecasting tasks.

\begin{table*}[!t]
	\centering
	\caption{Zero-Shot Forecasting Performance of VOLT and Existing Time-Series Foundation Models.}
	\label{tab:model_performance_foundation}
	\renewcommand{\arraystretch}{1.15}

		\begin{tabular}{cccccccccc}
			\toprule[1.2pt]
			Data Type & Metric
			& \makecell{VOLT\\(ours)}
			& \makecell{Aurora\\(2026)}
			& \makecell{Toto-2.0\\(2026)}
			& \makecell{Chronos-2\\(2025)}
			& \makecell{Moirai 2.0\\(2025)}
			& \makecell{Chronos-1\\(2024)}
			& \makecell{Moirai 1.0\\(2024)}
			& \makecell{TimesFM-2.5\\(2024)} \\
			\midrule
			\multirow{3}{*}{Load}
			& MAE  & $\mathbf{0.0137}$ & 0.0345 & 0.0244 & \underline{0.0213} & 0.0246 & 0.0301 & 0.0501 & 0.0323 \\
			& RMSE & $\mathbf{0.0207}$ & 0.0498 & 0.0359 & \underline{0.0307} & 0.0364 & 0.0431 & 0.0681 & 0.0458 \\
			& $R^2$ & $\mathbf{0.9782}$ & 0.8731 & 0.9343 & \underline{0.9518} & 0.9323 & 0.9052 & 0.7633 & 0.8930 \\
			\midrule
			\multirow{3}{*}{PV}
			& MAE  & $\mathbf{0.0276}$ & 0.0930 & 0.0421 & \underline{0.0312} & 0.0499 & 0.0550 & 0.1418 & 0.0422 \\
			& RMSE & $\mathbf{0.0567}$ & 0.1504 & 0.0891 & \underline{0.0655} & 0.1053 & 0.1093 & 0.2572 & 0.0747 \\
			& $R^2$ & $\mathbf{0.9534}$ & 0.6726 & 0.8852 & \underline{0.9380} & 0.8397 & 0.8272 & 0.0428 & 0.9192 \\
			\midrule
			\multirow{3}{*}{Wind}
			& MAE  & $\mathbf{0.0609}$ & 0.1438 & 0.1015 & \underline{0.0637} & 0.1284 & 0.1348 & 0.1409 & 0.0749 \\
			& RMSE & $\mathbf{0.0884}$ & 0.2000 & 0.1497 & \underline{0.0956} & 0.1864 & 0.1865 & 0.1995 & 0.1068 \\
			& $R^2$ & $\mathbf{0.8727}$ & 0.3485 & 0.6350 & \underline{0.8513} & 0.4340 & 0.4337 & 0.3517 & 0.8141 \\
			\bottomrule[1.2pt]
		\end{tabular}

\end{table*}

\begin{figure*}[!t]
	\centering
	\includegraphics[width=7in]{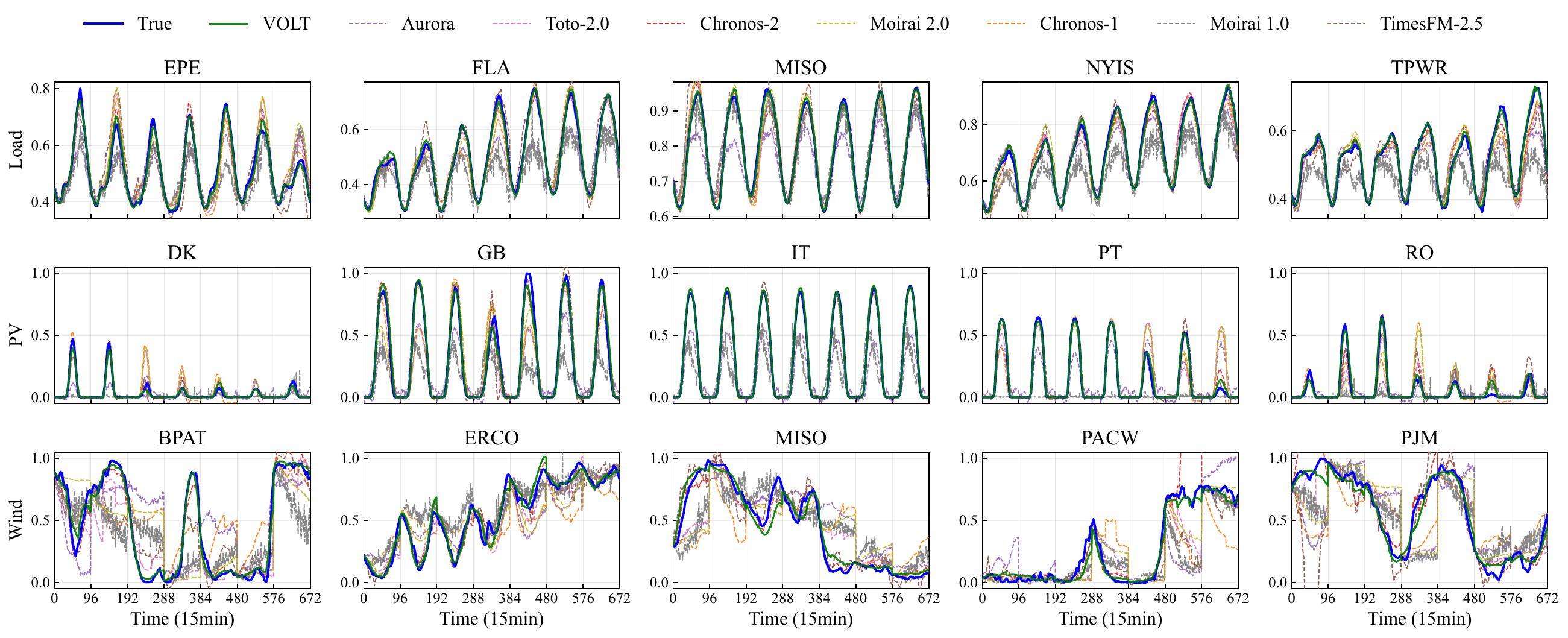}
	\caption{One-week rolling day-ahead zero-shot forecasting results on representative evaluation scenarios.}
	\label{zero-shot}
\end{figure*}

\subsubsection{Presentation of Forecasting Results}
To provide a more intuitive comparison among different foundation models, one-week rolling day-ahead forecasting is performed on the dataset for evaluation, and the results are presented in Fig.~\ref{zero-shot}, where representative scenarios with different characteristics are selected for each data type. 

As shown in Fig.~\ref{zero-shot}, VOLT exhibits the strongest capability in exploiting meteorological covariates among the evaluated time-series foundation models. For instance, in the EPE load forecasting case, the load decrease on the last day caused by a temperature drop is accurately captured only by VOLT. Similarly, in the BPAT wind forecasting case, the power peak around the 380th forecasting point, induced by a rapid increase in wind speed, is most accurately predicted by VOLT. This capability benefits from the explicit modeling of the target-relevant mixed covariate sequence in the covariate mixer and covariate decoder, as well as the effective use of this information in the RNN connector and covariate-biased decoder. Consequently, the proposed model achieves superior forecasting performance in power-system time-series forecasting tasks, where future meteorological covariates play a critical role.

It is also worth noting that, during the above zero-shot forecasting experiments, the proposed model is not explicitly provided with the task type, i.e., whether the target series corresponds to load, PV generation, or wind power generation. Nevertheless, it can infer the underlying data characteristics from the input time series and generate accurate task-specific forecasts through the MoE structure. For example, load forecasts naturally exhibit periodic similarity to their historical patterns; PV generation forecasts show zero output during nighttime; and wind power forecasts are characterized by more irregular fluctuations. This observation further demonstrates the general zero-shot forecasting capability of VOLT for time series in power systems.

\subsection{Comparison with End-to-end Supervised Models}
In this part, VOLT is compared with a set of end-to-end supervised models that require dataset-specific training before forecasting, including Informer~\cite{zhou2021informer}, DLinear~\cite{zeng2023transformers}, PatchTST~\cite{nietime}, iTransformer~\cite{liu2024itransformer}, and two recently proposed forecasting models specifically designed for power-system time-series data, i.e., UniMATS~\cite{11202297} and PowerMamba~\cite{11314771}. This comparison is intended to address an important question: why time-series foundation models are still needed when end-to-end supervised models can already achieve accurate forecasting performance.

Both full-shot and few-shot tests are conducted to emulate scenarios with sufficient and limited historical data, respectively, using the dataset for evaluation described in Section~\ref{subsubsec:test_dataset}. For the few-shot test, the last 365 days of each series are selected and chronologically divided into training, validation, and test sets with a ratio of $219:73:73$ ($3:1:1$). For the full-shot test, the complete series are used, where each series spans approximately 5--6 years. For a fair comparison, the test set is kept identical to that used in the few-shot test, i.e., the last 73 days of each series, while the remaining data are divided into training and validation sets with a ratio of $3:1$.

\subsubsection{Full-shot Test} 
In the full-shot test, each end-to-end supervised model is trained for 20 epochs on the training set of each of the 15 forecasting scenarios using the best hyperparameter configuration obtained from grid search. The best checkpoint is selected according to the validation performance and then evaluated on the test set. For VOLT, two training strategies are considered: \emph{i}) fine-tuning on the same training set as the end-to-end supervised models for 5 epochs; and \emph{ii}) direct zero-shot forecasting on the test set without any fine-tuning. The results are summarized in Table~\ref{tab:full-shot_test}.

\begin{table*}[!t]
	\centering
	\caption{Full-Shot Forecasting Performance of VOLT and End-to-End Supervised Models.}
	\label{tab:full-shot_test}
	\renewcommand{\arraystretch}{1.15}

		\begin{tabular}{cccccccccc}
			\toprule[1.2pt]
			Data Type & Metric
			& \makecell{VOLT\\(fine-tuned)}
			& \makecell{VOLT\\(zero-shot)}
			& \makecell{UniMATS\\(2026)}
			& \makecell{PowerMamba\\(2026)}
			& \makecell{iTransformer\\(2024)}
			& \makecell{PatchTST\\(2023)}
			& \makecell{DLinear\\(2023)}
			& \makecell{Informer\\(2021)} \\
			\midrule
			\multirow{3}{*}{Load}
			& MAE  & $\mathbf{0.0138}$ & \underline{0.0142} & 0.0179 & 0.0172 & 0.0185 & 0.0248 & 0.0262 & 0.0296 \\
			& RMSE & $\mathbf{0.0198}$ & \underline{0.0207} & 0.0239 & 0.0244 & 0.0253 & 0.0361 & 0.0388 & 0.0395 \\
			& $R^2$ & $\mathbf{0.9696}$ & \underline{0.9667} & 0.9555 & 0.9539 & 0.9503 & 0.8990 & 0.8829 & 0.8787 \\
			\midrule
			\multirow{3}{*}{PV}
			& MAE  & \underline{0.0411} & $\mathbf{0.0393}$ & 0.0474 & 0.0474 & 0.0469 & 0.0575 & 0.0596 & 0.0504 \\
			& RMSE & $\mathbf{0.0836}$ & \underline{0.0846} & 0.0861 & 0.0892 & 0.0883 & 0.1064 & 0.1113 & 0.0917 \\
			& $R^2$ & $\mathbf{0.9328}$ & \underline{0.9312} & 0.9287 & 0.9236 & 0.9251 & 0.8911 & 0.8809 & 0.9192 \\
			\midrule
			\multirow{3}{*}{Wind}
			& MAE  & $\mathbf{0.0626}$ & \underline{0.0695} & 0.0766 & 0.0779 & 0.0802 & 0.1585 & 0.1617 & 0.0820 \\
			& RMSE & $\mathbf{0.0867}$ & \underline{0.0968} & 0.1015 & 0.1054 & 0.1062 & 0.2093 & 0.2114 & 0.1070 \\
			& $R^2$ & $\mathbf{0.9120}$ & \underline{0.8903} & 0.8794 & 0.8698 & 0.8679 & 0.4866 & 0.4765 & 0.8658 \\
			\bottomrule[1.2pt]
		\end{tabular}

\end{table*}

As shown in Table~\ref{tab:full-shot_test}, fine-tuning generally improves the performance of VOLT on each dataset, and the fine-tuned VOLT achieves the best forecasting accuracy among all compared models. This indicates that pre-training followed by downstream task fine-tuning is the most effective way to deploy the proposed model when sufficient historical data are available. It is worth noting that, even in the zero-shot setting, VOLT still outperforms the end-to-end supervised models trained on individual datasets. This advantage may stem from pre-training on related series, which exposes VOLT to broader temporal patterns than models trained on a single dataset.

\subsubsection{Few-shot Test}
In the few-shot test, the training and evaluation procedures are consistent with those used in the full-shot test, except that the lengths of the training and validation data are substantially reduced. This setting can be regarded as a practical scenario for forecasting newly commissioned renewable power plants or load areas with limited historical records. The results are summarized in Table~\ref{tab:few-shot_test}.

\begin{table*}[!t]
	\centering
	\caption{Few-Shot Forecasting Performance of VOLT and End-to-End Supervised Models.}
	\label{tab:few-shot_test}
	\renewcommand{\arraystretch}{1.15}

		\begin{tabular}{cccccccccc}
			\toprule[1.2pt]
			Data Type & Metric
			& \makecell{VOLT\\(fine-tuned)}
			& \makecell{VOLT\\(zero-shot)}
			& \makecell{UniMATS\\(2026)}
			& \makecell{PowerMamba\\(2026)}
			& \makecell{iTransformer\\(2024)}
			& \makecell{PatchTST\\(2023)}
			& \makecell{DLinear\\(2023)}
			& \makecell{Informer\\(2021)} \\
			\midrule
			\multirow{3}{*}{Load}
			& MAE  & $\mathbf{0.0141}$ & \underline{0.0142} & 0.0311 & 0.0268 & 0.0262 & 0.0281 & 0.0267 & 0.0592 \\
			& RMSE & $\mathbf{0.0203}$ & \underline{0.0207} & 0.0409 & 0.0372 & 0.0359 & 0.0398 & 0.0389 & 0.0763 \\
			& $R^2$ & $\mathbf{0.9679}$ & \underline{0.9667} & 0.8703 & 0.8925 & 0.9002 & 0.8769 & 0.8827 & 0.5482 \\
			\midrule
			\multirow{3}{*}{PV}
			& MAE  & \underline{0.0412} & $\mathbf{0.0393}$ & 0.0543 & 0.0516 & 0.0559 & 0.0611 & 0.0628 & 0.0746 \\
			& RMSE & $\mathbf{0.0846}$ & $\mathbf{0.0846}$ & \underline{0.0876} & 0.0938 & 0.0981 & 0.1088 & 0.1124 & 0.1210 \\
			& $R^2$ & $\mathbf{0.9312}$ & $\mathbf{0.9312}$ & \underline{0.9262} & 0.9155 & 0.9076 & 0.8862 & 0.8786 & 0.8593 \\
			\midrule
			\multirow{3}{*}{Wind}
			& MAE  & $\mathbf{0.0659}$ & \underline{0.0695} & 0.0906 & 0.1025 & 0.1060 & 0.1729 & 0.1655 & 0.1078 \\
			& RMSE & $\mathbf{0.0916}$ & \underline{0.0968} & 0.1174 & 0.1342 & 0.1453 & 0.2217 & 0.2164 & 0.1462 \\
			& $R^2$ & $\mathbf{0.9016}$ & \underline{0.8903} & 0.8387 & 0.7889 & 0.7526 & 0.4242 & 0.4512 & 0.7498 \\
			\bottomrule[1.2pt]
		\end{tabular}

\end{table*}

As shown in Table~\ref{tab:few-shot_test}, Relative to the full-shot setting, the limited training history in the few-shot setting degrades the performance of end-to-end supervised models, as it provides insufficient coverage of annual patterns and increases susceptibility to noise and overfitting. Accordingly, the load forecasting RMSEs of Informer, iTransformer, and UniMATS increase by 93.2\%, 41.9\%, and 71.1\%, respectively. In contrast, by leveraging pre-trained representations, few-shot fine-tuning still yields modest gains for VOLT and maintains the best overall performance. Because zero-shot VOLT uses no downstream training data, its results are identical to those in Table~\ref{tab:full-shot_test} and remain close to the few-shot fine-tuned results. These findings support direct zero-shot forecasting when historical data are scarce.

Overall, downstream fine-tuning further improves VOLT when sufficient historical data are available, whereas direct zero-shot forecasting provides competitive accuracy without task-specific training when data are scarce. These results highlight the practical value of pre-trained time-series foundation models for power-system forecasting, especially in the context of the rapid deployment of newly commissioned renewable power plants and the gradual evolution of load characteristics.

\subsection{Ablation Study}

To verify the effectiveness of the proposed covariate mixer, covariate decoder, RNN connector, and covariate-biased decoder, four variants of VOLT are designed for ablation studies. In variant 1, the mixed covariate is obtained by directly averaging all covariates, instead of using the time-weighted MCC-based least-squares formulation in the covariate mixer. In variant 2, the covariate decoder is removed, and $\widetilde{\bm{H}}_{\mathrm{Z}}$ is directly used in the subsequent RNN connector and covariate-biased decoder, instead of computing $\widetilde{\bm{H}}_{\mathrm{Z}}^{\mathrm{dec}}$. In variant 3, the RNN connector is removed, and the last token of $\bm{H}_{\mathrm{X}}^{\mathrm{enc}}$ is repeated $Q$ times to construct the approximate future target representation $\widehat{\bm{H}}_{\mathrm Y}$, which is the same strategy used in Aurora~\cite{wuaurora}. In variant 4, the covariate-guided attention bias $\bm{B}\in\mathbb{R}^{Q\times P}$ is removed from the biased cross-attention module in the covariate-biased decoder, thereby reducing it to standard cross-attention.

Each variant is pre-trained from scratch using the same setting described in Section~\ref{training_details} and evaluated under the same zero-shot testing protocol described in Section~\ref{zero-shot_tests_with_foundation_models}. The results are summarized in Table~\ref{tab:ablation_study}.

\begin{table}[!h]
	\centering
	\caption{Zero-Shot Forecasting Performance of VOLT and Its Variants.}
	\label{tab:ablation_study}
	\renewcommand{\arraystretch}{1.15}
	\resizebox{\columnwidth}{!}{
		\begin{tabular}{ccccccc}
			\toprule[1.2pt]
			Data Type & Metric
			& \makecell{VOLT\\(original)}
			& \makecell{VOLT\\(variant 1)}
			& \makecell{VOLT\\(variant 2)}
			& \makecell{VOLT\\(variant 3)}
			& \makecell{VOLT\\(variant 4)} \\
			\midrule
			\multirow{3}{*}{Load}
			& MAE  & $\mathbf{0.0137}$ & 0.0156 & 0.0197 & 0.0173 & \underline{0.0155} \\
			& RMSE & $\mathbf{0.0207}$ & \underline{0.0225} & 0.0293 & 0.0246 & 0.0227 \\
			& $R^2$ & $\mathbf{0.9782}$ & \underline{0.9730} & 0.9543 & 0.9679 & 0.9726 \\
			\midrule
			\multirow{3}{*}{PV}
			& MAE  & $\mathbf{0.0276}$ & \underline{0.0319} & 0.0330 & 0.0343 & 0.0322 \\
			& RMSE & $\mathbf{0.0567}$ & 0.0650 & 0.0692 & 0.0655 & \underline{0.0644} \\
			& $R^2$ & $\mathbf{0.9534}$ & 0.9492 & 0.9423 & 0.9484 & \underline{0.9501} \\
			\midrule
			\multirow{3}{*}{Wind}
			& MAE  & $\mathbf{0.0609}$ & 0.0655 & 0.0734 & \underline{0.0653} & 0.0662 \\
			& RMSE & $\mathbf{0.0884}$ & \underline{0.0935} & 0.1084 & 0.0939 & 0.0950 \\
			& $R^2$ & 0.8727 & $\mathbf{0.8881}$ & 0.8497 & \underline{0.8872} & 0.8846 \\
			\bottomrule[1.2pt]
		\end{tabular}
	}
\end{table}

As shown in Table~\ref{tab:ablation_study}, except for the $R^2$ metric in wind power forecasting, the original VOLT outperforms all variants across the remaining metrics after being pre-trained on the same dataset. This verifies that each proposed component contributes to improving the forecasting capability of VOLT. In addition, variant 2 yields the worst performance among all variants, highlighting the importance of the covariate decoder in extracting nonlinear covariate-related information from the mixed covariate representation. This result further confirms the critical role of covariate information in power-system time-series forecasting tasks.

\subsection{Model Efficiency Analysis}
To compare the computational efficiency of different foundation models, VOLT is evaluated against the covariate-aware foundation models considered in Section~\ref{zero-shot_tests_with_foundation_models}, including Moirai 1.0, TimesFM-2.5, Chronos-2, and Toto-2.0. The look-back window length, forecasting horizon, and number of covariates are set to $T=864$, $H=96$, and $C=20$, respectively, with a batch size of 1, and all models are evaluated using bfloat16 (bf16) precision. Inference is repeated 10 times on a single NVIDIA A100 GPU and an Intel Xeon Platinum 8360H CPU, and the average inference time is reported. In addition, the number of model parameters, peak GPU memory usage during inference, and floating point operations (FLOPs) are recorded. The results are summarized in Table~\ref{tab:model_efficiency}.

\begin{table}[!h]
	\centering
	\caption{Computational Efficiency Comparison of Covariate-Aware Foundation Models.}
	\label{tab:model_efficiency}
	\renewcommand{\arraystretch}{1.15}
	\resizebox{\columnwidth}{!}{
		\begin{tabular}{ccccc}
			\toprule[1.2pt]
			Model & \makecell{Number of\\Parameters (M)} & \makecell{Inference\\Memory (MB)} & \makecell{Inference\\Time (ms)} & FLOPs \\
			\midrule
			Moirai 1.0   & 311            & 1288            & 73.7             & 4.3 $\times 10^{11}$ \\
			TimesFM-2.5  & 231            & 901             & 134.3            & \underline{2.5 $\times 10^{10}$} \\
			Chronos-2    & \underline{119} & \underline{514} & $\mathbf{30.4}$  & 3.0 $\times 10^{11}$ \\
			Toto-2.0     & 2454           & 9732            & 244.1            & 3.1 $\times 10^{12}$ \\
			VOLT      & $\mathbf{97}$  & $\mathbf{409}$  & \underline{73.0} & $\mathbf{6.0 \times 10^{9}}$ \\
			\bottomrule[1.2pt]
		\end{tabular}
	}
\end{table}

As shown in Table~\ref{tab:model_efficiency}, compared with the other covariate-aware foundation models, VOLT has the fewest parameters, the lowest inference memory usage, and the lowest FLOPs, while achieving the second-fastest inference speed. These results demonstrate that the proposed model maintains high computational efficiency even when the number of covariates is relatively large. This efficiency mainly benefits from the $\mathcal{O}(C)$ covariate-attention computation in the covariate decoder. It is also worth noting that, with a batch size of 1 and $C=20$, VOLT requires only 409 MB of GPU memory for a single forward pass. This enables VOLT to run on most consumer-grade GPUs, thereby greatly improving its practical applicability.

\section{Conclusion}
This paper proposed VOLT, a covariate-informed foundation model for universal time-series forecasting of power systems. The proposed model supports zero-shot forecasting for load, PV generation, and wind power generation, while accommodating variable input/output lengths, variable numbers of covariates, and different temporal resolutions. Extensive case studies demonstrate that VOLT achieves superior zero-shot performance compared with existing time-series foundation models, reducing the RMSE by 32.6\%, 13.4\%, and 7.53\% for load, PV generation, and wind power generation, respectively, compared with the second-best model. It also outperforms representative end-to-end supervised models in both full-shot and few-shot settings. In addition, VOLT requires fewer parameters, lower inference memory, and lower FLOPs than existing covariate-aware foundation models, enabling deployment and inference on consumer-grade GPUs.

Future work will focus on extending the proposed framework in several directions. First, the forecasting horizon will be further expanded from day-ahead forecasting to longer-term forecasting, such as week-ahead forecasting. Second, probabilistic forecasting will be incorporated to quantify prediction uncertainty and support risk-aware power-system decision-making. Third, more types of power-system time-series data, such as electricity price data, will be included in the pre-training dataset to further enhance the transferability and generalization capability of the foundation model.

\bibliographystyle{IEEEtran}
\bibliography{refs}
\end{document}